\documentclass[twocolumn]{aastex701}

\begin{document}

\title{A Two-Station Search for Extragalactic Sub-Minute Optical Bursts}

\author[0000-0001-6013-1131,gname='Guillem',sname='Megias Homar']{G. Megias Homar}
\affiliation{California Institute of Technology, 1200 E. California Blvd., Pasadena, CA 91125, USA}
\email[show]{gmegias@caltech.edu}
\correspondingauthor{Guillem Megias Homar}

\author[0009-0008-2179-8943, sname='Marshall']{W. J. Marshall}
\affiliation{Department of Physics and Astronomy, The University of North Carolina at Chapel Hill, 120 E. Cameron Avenue, Chapel Hill, NC 27599-3255, USA}
\email{willmar@unc.edu}

\author[0000-0002-6339-6706, sname='Corbett']{H. Corbett}
\affiliation{Department of Physics and Astronomy, The University of North Carolina at Chapel Hill, 120 E. Cameron Avenue, Chapel Hill, NC 27599-3255, USA}
\email{htc@unc.edu}

\author[orcid=0000-0001-5390-8563,sname='Kulkarni']{S. R. Kulkarni}
\affiliation{California Institute of Technology, 1200 E. California Blvd., Pasadena, CA 91125, USA}
\email{srk@astro.caltech.edu}

\author[orcid=0000-0001-9380-6457,sname='Law']{N. M. Law}
\affiliation{Department of Physics and Astronomy, The University of North Carolina at Chapel Hill, 120 E. Cameron Avenue, Chapel Hill, NC 27599-3255, USA}
\email{nmlaw@physics.unc.edu}

\author[orcid=0000-0002-5619-4938,sname='Kasliwal']{M. M. Kasliwal}
\affiliation{California Institute of Technology, 1200 E. California Blvd., Pasadena, CA 91125, USA}
\email{mansi@astro.caltech.edu}

\author[orcid=0000-0002-3168-0139,sname='Graham']{M. J. Graham}
\affiliation{California Institute of Technology, 1200 E. California Blvd., Pasadena, CA 91125, USA}
\email{mjg@caltech.edu}

%% Use the \collaboration command to identify collaborations. This command
%% takes an optional argument that is either a number or the word "all"
%% which tells the compiler how many of the authors above the command to
%% show. For example "\collaboration[all]{(DELVE Collaboration)}" wil include
%% all the authors above this command.
%%
%% Mark off the abstract in the ``abstract'' environment. 
\begin{abstract}
Searches for sub-minute optical bursts (SMOBs) are limited by false positives from satellites and space debris glints,
making single-station detections difficult to validate.
We report results from a two-station pilot campaign using the 48-inch Oschin telescope (Zwicky Transient Facility; Palomar, California) and the Argus Deep Field Demonstrator (ADDem), an array of six co-pointed 20-cm Cassegrain telescopes (Sierra Remote Observatories; Fresno, California).
The facilities are separated by a 472-km-long baseline, producing a parallax $\gtrsim 1''$ for sources closer than 0.65\,AU.
Over 13 nights, we obtained 9.36\,hr of simultaneous open-shutter observations, corresponding to an area–time exposure of $106.7\,{\rm deg^2\,hr}$. 
The campaign sampled fields with Earth's umbra extending to distances of 550--2,300\,km, limiting glint suppression to low-Earth orbit. 
Cross-matching detections from both facilities yielded one stellar flare and five known Solar System objects, but no SMOBs. We set a 95\% confidence upper limit of $0.028$\,deg$^{-2}$\,hr$^{-1}$ ($0.68$\,deg$^{-2}$\,day$^{-1}$) for events brighter than $V\sim 17.5\,{\rm mag}$ lasting at least 60\,s.
We show that satellite glints can produce coincident detections across all ADDem cameras, demonstrating that single-site Large-N, Small-D (LNSD) telescope arrays remain susceptible to this foreground of false positives.
In contrast, simultaneous observations from geographically separated sites can reject nearby foregrounds through parallax.
As wide-field, high-cadence surveys move toward all-sky coverage, multi-station observing offers a practical route to probe the sub-minute transient sky.

\end{abstract}

%% Keywords should appear after the \end{abstract} command. 
%% The AAS Journals now uses Unified Astronomy Thesaurus (UAT) concepts:
%% https://astrothesaurus.org
%% You will be asked to selected these concepts during the submission process
%% but this old "keyword" functionality is maintained in case authors want
%% to include these concepts in their preprints.
%%
%% You can use the \uat command to link your UAT concepts back its source.
\keywords{\uat{Time domain astronomy}{2109} --- \uat{Sky surveys}{1464} --- \uat{Transient sources}{1851} --- \uat{Artificial satellites}{68} ---\uat{Parallax}{1197} --- \uat{Transient detection}{1957} }

%% From the front matter, we move on to the body of the paper.
%% Sections are demarcated by \section and \subsection, respectively.
%% Observe the use of the LaTeX \label
%% command after the \subsection to give a symbolic KEY to the
%% subsection for cross-referencing in a \ref command.
%% You can use LaTeX's \ref and \label commands to keep track of
%% cross-references to sections, equations, tables, and figures.
%% That way, if you change the order of any elements, LaTeX will
%% automatically renumber them.

\section{Introduction}

The discovery of gamma-ray bursts in 1973 \citep[GRBs;][]{Klebesadel1973} sowed the seeds for searches for optical flashes.
\cite{Schaefer1981} searched archival photographic plates covering known GRBs positions and claimed detections of optical flashes.
Over time similar searches led to other detections but most of these were traced to stellar flares, plate defects and satellite glints.
To suppress these false positives, \citet{Schaefer1984} pursued simultaneous observations of the same fields with two identical, wide-field 0.4-m Schmidt telescopes separated by a continental baseline (CTIO and Kitt Peak; $\sim8{,}100$\,km).
A similar two-site approach was proposed for the Explosive Transient Camera (ETC), but only one station became operational \citep{Ricker1991, Vanderspek1994}.
These searches did not yield optical flashes.

The advent of CCD detectors and the failure of archival plate searches motivated real-time searches for optical counterparts to GRBs.
ROSTE-I (Robotic Optical Transient Search Experiment) detected a bright, $V\approx 9$\,mag, burst 40 seconds following the onset of GRB 990123 \citep{Akerlof1999}.
Surprisingly, observations of prompt optical flashes of GRBs remain rare, despite the routine detection of longer-lived multiwavelength afterglows.

Optical transient searches subsequently expanded beyond counterparts to GRBs.
Repeated wide-field imaging and image subtraction enabled blind searches for
supernovae, novae, stellar flares, variable stars, tidal disruption events, and other transient sources.
Surveys such as CRTS \citep{Djorgovski2011}, PTF \citep{Law2009}, and ZTF \citep{Bellm2019}
progressively increased the sky coverage and cadence.
LSST will extend these searches to greater depth \citep{Ivezic2019}.
With typical exposure times of 30--60\,s and revisit cadences of hours to days,
these surveys can detect sub-minute transients 
but generally cannot resolve their temporal evolution or constrain their durations.
Recently, high-speed CMOS detectors have enabled wide-field observations at second and sub-second cadences (e.g., Tomo-e Gozen, W-FAST, LAST, and the upcoming Argus Array).

Optical transients are now known on timescales from days to hours and, increasingly, on minute timescales.
The discovery of AT2018cow demonstrated that extragalactic fast blue optical transients (FBOTs) can evolve on $\sim10\,$d timescales \citep{Prentice2018}.
Recent FBOT-like discoveries have pushed this phenomenology to minute timescales \citep{Ho2023}.

Despite this progress, sub-minute optical bursts (SMOBs) remain elusive.
Such transients may reveal counterparts to GRB and FRBs, sub-minute stellar flares or other kinds of unknown phenomena.
SMOBs are expected to appear PSF-like, in contrast to Fast Optical Bursts (FOBs) which would produce structured PSFs due to their millisecond duration with respect to atmospheric seeing timescales \citep{MegiasHomar2023}.

The problem of satellite glints masquerading as astrophysical transients was first recognized by \cite{Schaefer1987}.
Surveys with 1-m-class telescopes have now established that brief sunlight reflections from space debris can produce PSF-like signatures \citep{karpov2016,Corbett2020,Nir2021,Karpov2023}.
This source of contamination has become increasingly prevalent as the population of satellites and orbital debris has grown.
\cite{Tanaka2025} reported an average cumulative glint rate of $\sim4.7\,{\rm deg^{-2}\,hr^{-1}}$ to 15.5\,mag in 0.5-s exposures.
Although many glints appear in linear sequences of flashes (“tracklets”) characteristic of tumbling satellites,
glints can also appear isolated, making them difficult to distinguish from genuine astrophysical transients \citep{MegiasHomar2026b}.
Such glints originate from satellites and space debris in low-Earth orbit (LEO), medium-Earth orbit (MEO), and geosynchronous orbit (GEO) \citep{Nir2021, MegiasHomar2026b}.

One approach to suppress this foreground is to observe through the Earth's shadow, where reflected sunlight is suppressed.
The effectiveness of this method depends on the depth of the shadow along the line of sight.
Using Tomo-e Gozen on the Kiso 41-inch telescope, \cite{Arima2026} conducted a search in the deep umbra.
They found a 17-mag 2-s event, with an inferred rate of $3.4 \times 10^{-2}\,{\rm deg^{-2}\,day^{-1}}$.
Its morphology changed between the two frames, becoming elongated in the second exposure. 
The authors show that an artificial object reflecting sunlight would have to lie at $\gtrsim10^5$ km to remain illuminated along this line of sight \citep{Arima2026}.
Although the authors' estimates disfavor orbital and atmospheric origins,
we regard these as the most plausible explanations, as neither foreground is suppressed by observing within the Earth's umbra.

A different approach is to require simultaneous observations from two (or more) geographically separated sites, as demonstrated in early two-station optical-flash experiments \citep{Schaefer1984}.
Such observations can reject detector artifacts through coincidence and distinguish nearby foreground events from celestial sources through parallax.
Despite these advantages, this strategy has not been adopted by modern time-domain surveys.

Here, we report on a modern two-station pilot campaign using 
the Zwicky Transient Facility (ZTF) on the Oschin 48-inch  telescope (Palomar, CA; \citealt{Bellm2019}) and 
the six 20-cm Cassegrain telescopes of the Argus Deep-field Demonstrator (ADDem), a prototype of the Argus Array (near Fresno, CA; \citealt{Marshall2026}). The two sites are separated by a baseline of $\sim\,472\,$km, such that sources closer than $\sim0.65$ AU would exhibit a parallax greater than $1''$, assuming the full baseline is perpendicular to the line of sight.

The paper is organized as follows.
In \S\ref{data} we describe the observations and cross-matching pipeline.
In \S\ref{results} we present the resulting search yield and inferred upper limits on the SMOBs rates.
In \S\ref{discussion}, we examine the candidate events, compare our upper limit rates with published studies, and demonstrate that Large-N, Small-D (LNSD) telescope arrays remain susceptible to coincident satellite glints when operating from a single site.
Finally, in \S\ref{conclusion}, we summarize our findings and outline the requirements for a competitive follow-up campaign.

\section{Observations and Methods}\label{data}

\subsection{Dataset}

\begin{figure*}[ht!]
    \centering
    \includegraphics[width=\linewidth]{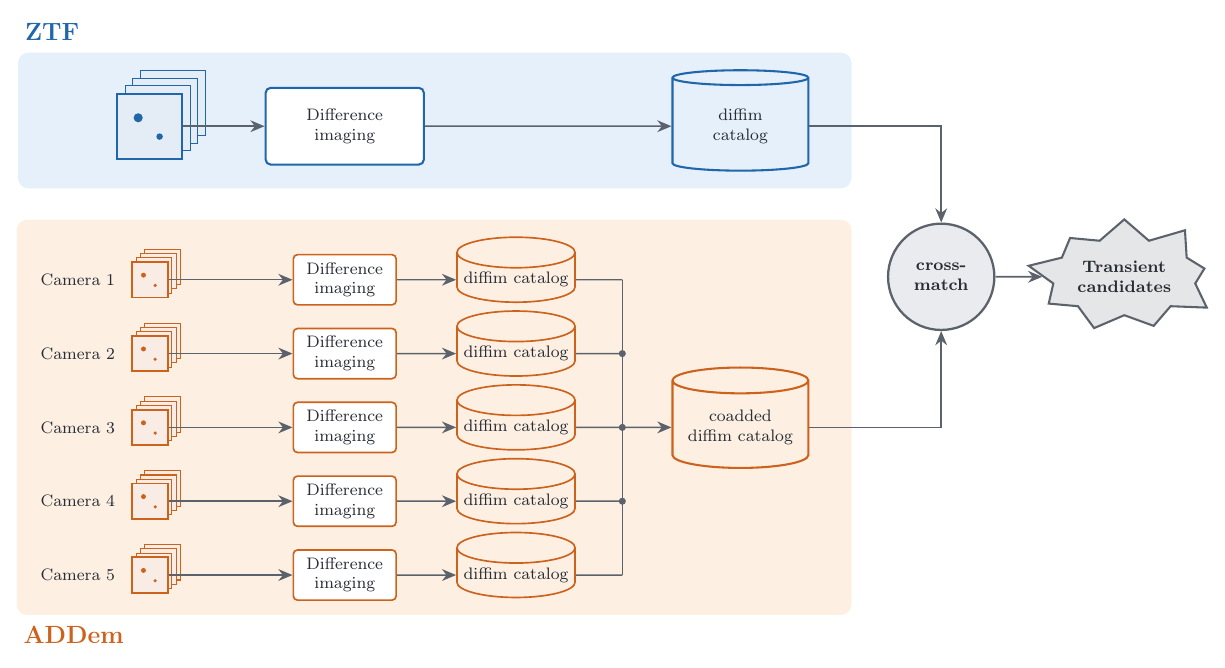}
    \caption{Schematic overview of the two-station coincidence search. ZTF difference-image detections are filtered and consolidated by source ID, while ADDem difference image catalogs are merged across the active cameras. The resulting catalogs are cross-matched for exposure pairs overlapping in both sky position and time.}
    \label{fig:schematic}
\end{figure*}

From 2026 June 11 to 23, ZTF and ADDem conducted co-pointed observations over 13 consecutive nights, 
with two one-hour sessions per night: 
one following astronomical twilight and another around local midnight.
The campaign comprised 26\,hr of scheduled co-pointing, yielding 9.36\,hr of simultaneous open-shutter coverage (14.9\,hr including shutter-closed intervals).
Neither set of observations probed the deep umbra. 
The twilight observations (6.2\,hr) targeted fields where Earth's umbra extended to 550--880\,km along the line of sight,
while the midnight observations (8.7\,hr) targeted shadow fields with umbral depths of 1,400--2,300\,km.
Glint suppression of the midnight fields was therefore limited to LEO.

%\begin{figure}[ht!]
%    \centering
%    \includegraphics[width=\linewidth]{ztf_argus_coverage.png}
%    \caption{Coverage of copointed pairs during the co-pointing experiment.}
%    \label{fig:ztf_coverage}
%\end{figure}

ZTF obtained 30-s exposures in $g$-band (400--550\,nm),
while ADDem obtained 60-s exposures through a Bessell $V$ filter (490--575\,nm).
The median PSF FWHM was $1\farcs86$ for ZTF and $3\farcs22$ for ADDem.
The 30-s limiting magnitudes were $g\simeq20.6$ and $V\simeq18.2$, respectively, with the latter corresponding to $V\simeq18.6$ in 60-s.
ZTF observed standard survey fields with existing reference templates,
while ADDem began observing approximately 50\,min earlier and continued observing after ZTF finished to construct templates for image subtraction.
Only five of ADDem's six cameras were used, with the sixth one excluded because of alignment issues.

The ZTF dataset comprised 1,796 exposures across 25 distinct fields,
totaling 14.97\,hr of open-shutter time and 1,175\,${\rm deg^2}$ of effective surveyed area.
ADDem obtained 983 exposure epochs, totaling a reported 17.0\,hr of open-shutter time and 274\,${\rm deg^2}$ of effective surveyed area.
We identified 1,695 ZTF–ADDem exposure pairs overlapping in sky position and time,
corresponding to a simultaneous area–time coverage of 106.7\,${\rm deg^2}$\,hr.
The instrument parameters and observing statistics are summarized in Table \ref{tab:ztf_summary}.
%The overlapping sky coverage is shown in Figure \ref{fig:ztf_coverage}.

\begin{table}[b]
\centering
\caption{Overview of the ZTF–ADDem observing campaign, including instrument characteristics.}
\label{tab:ztf_summary}
\begin{tabular}{lcc}
\hline\hline
Quantity & ZTF & ADDem \\
\hline
\multicolumn{3}{l}{\textit{Instrument parameters}} \\
Exposure time & 30\,s & 60\,s \\
Pixel scale & 1$^{\prime\prime}$ & 1$\farcs$4 \\
Filter & $g$ & Bessell $V$ \\
Wavelength range & 400--550\,nm & 490--575\,nm \\
Field of view & $\sim47$\,deg$^2$ & $\sim11.4$\,deg$^2$ \\
Limiting magnitude (30\,s) & $g\simeq20.6$ & $V\simeq18.2$ \\

\hline
\multicolumn{3}{l}{\textit{Campaign statistics}} \\
Median PSF FWHM & 1$\farcs$8 & 3$\farcs$22 \\
Number of exposures & 1,796 & 983 \\
Total open-shutter time & 14.9\,hr & 17.0\,hr \\
Effective surveyed area & 1,175\,deg$^2$ & 274\,deg$^2$ \\

\hline
\multicolumn{3}{l}{\textit{Simultaneous coverage}} \\
Overlapping time & \multicolumn{2}{c}{9.36\,hr} \\
Simultaneous areal exposure & \multicolumn{2}{c}{106.7\,deg$^2$\,hr} \\

\hline\hline
\end{tabular}
\end{table}

\subsection{Data Reduction}\label{methods}

We retrieved ZTF alert packets for all campaign exposures,
organized by CCD quadrant and exposure.
ZTF alerts are generated by the real-time pipeline from detections in difference images (for more details, see \citealt{Masci2019}).
The faintest alert in the sample is 21.05\,mag, and 43\% are
negative-flux detections.
We applied no real--bogus cut \citep{Duev2019}, in order to test how effectively two-station coincidence rejects artifacts and foregrounds.

For each 60-s ADDem exposure, we constructed a difference image by subtracting a reference coadd of 60–90 exposures (1--1.5\,hr) obtained earlier or later the same night.
Detections from the five active cameras were merged into a single catalog per exposure, removing duplicates in overlapping regions.
Each catalog entry recorded both the number of cameras that detected the source and the number whose fields of view covered its position.
We then cross-matched these catalogs against ZTF alerts for the 1,638 temporally overlapping ADDem–ZTF exposure pairs (involving 1,205 distinct ZTF exposures).
We considered detections from the two facilities to be coincident if their angular separation was less than $3''$.
The resulting matches constitute our final sample of two-station transient candidates.
The analysis pipeline is summarized in Figure~\ref{fig:schematic}.

\section{Results}\label{results}
\subsection{Candidate Population}

Over the 13 nights, ADDem produced 983 difference-image catalogs containing 29.6 million detections, corresponding to 7.30 million unique sources.
ZTF obtained 1,796 30-s $g$-band exposures, yielding 670,629 alerts associated with 152,914 unique sources\footnote{ADDem detections are dominated by image-subtraction residuals, resulting in a larger number of difference imaging sources.}.
Of these ZTF exposures, 1,205 overlap an ADDem exposure in both time and sky footprint, yielding 96,708 coincident alerts.
Cross-matching ADDem sources with ZTF alerts within $3''$ and requiring temporal overlap yielded 2,597 two-station detections.
Primarily an engineering prototype, ADDem was developed for long-term coaddition performance tests, rather than transient detection and alert generation.
Consequently, its difference-imaging detections included artifacts due to limited vetting capabilities.
We therefore required each source to be detected by at least two ADDem cameras in the same exposure,
reducing the sample to 1,392 coincident detections.
We restrict the following analysis to this sample.

Of the 1,392 two-station detections, 1,368 had previous ZTF detections on an earlier night and are, therefore, known variable sources rather than transients.
We visually inspected the remaining 24 candidates. 
Eighteen were identified as subtraction residuals near bright stars: 
five with negative flux 
and thirteen with positive flux
(the latter with ZTF real-bogus scores $\leq 0.4$, within $1\farcs4$--$7\farcs6$ of a reference star, and persisting over 5--26 consecutive ADDem exposures).
Five of the remaining two-station detections are cataloged main-belt asteroids.
The remaining two-station candidate, 
ZTF26abcvhox, is a genuine M-dwarf flare,
detected in ten consecutive ZTF alerts and two ADDem exposures.
We examine the stellar flare and asteroid detections in detail in \S\ref{discussion}.
After vetting, no SMOB candidates remain.

\subsection{Upper Limits}

We detected no SMOBs in our search.
Given the simultaneous area--time exposure of 106.7\,deg$^2$\,hr, we derive a 95\% confidence upper limit on the SMOBs rate of $0.028$\,deg$^{-2}$\,hr$^{-1}$ ($0.68$\,deg$^{-2}$\,day$^{-1}$).
Our sensitivity is limited by ADDem, with a conservative joint detection threshold of $V\simeq17.5$\,mag for events lasting at least 60\,s.
Because both telescopes integrate for tens of seconds, shorter events are diluted by $2.5\log_{10}(t_{\rm exp}/\tau)$ (where $\tau$ is the burst duration).
Consequently, the same limit applies to events brighter than 16.7\,mag for 30-s events, 15.5\,mag for 10-s events, and 13.0\,mag for 1-s events.

\begin{figure}
    \centering
    \includegraphics[width=\linewidth]{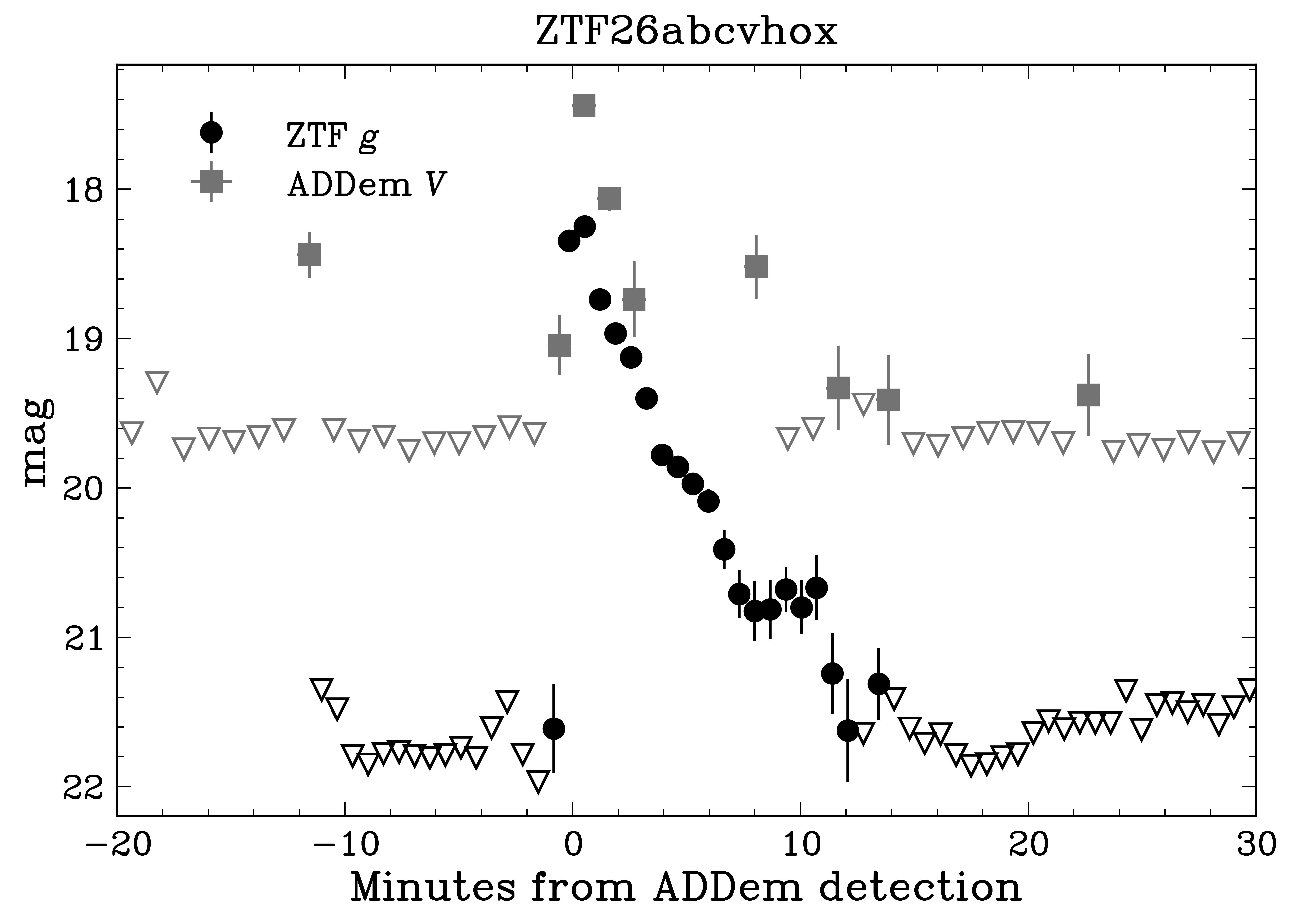}
    \caption{
    ZTF and ADDem light curves of ZTF26abcvhox (RA $=224.74803^\circ$, Dec $=+47.29157^\circ$), an M-dwarf flare detected by all five ADDem cameras.
    Black circles show ZTF $g$-band forced photometry (30\,s), while gray squares show ADDem forced photometry (60\,s), combining measurements from all cameras.
    Open triangles indicate $3\sigma$ upper limits in the same colours.
    Times are measured at exposure midpoints relative to the ADDem exposure associated with the first cross-match.
    The ADDem detection 11.5 min before the peak had no simultaneous ZTF coverage.}
    \label{fig:first_event}
\end{figure}

\section{Discussion}\label{discussion}

\subsection{Candidate Events}
We examine the genuine two-station detections that survived artifact rejection: the stellar flare ZTF26abcvhox and five cataloged main-belt asteroids. Their photometric and astrometric properties allow us to establish their origins.

\subsubsection{ZTF26abcvhox}
ZTF26abcvhox is likely a stellar flare associated with Gaia DR3 1587458910905326848, a $G=20.75$ source with $BP-RP=2.08$ located $0\farcs08$ from the ZTF alert position.
Its Pan-STARRS1 colours ($r-i=2.0$, $i-z=1.0$) are those of an M5--M6 dwarf at $\sim$200--250\,pc, with a quiescent magnitude of $g=23.1$.
Forced photometry of 61 ZTF difference images obtained within $\pm30$ min of the event (see Figure~\ref{fig:first_event}) shows that the source was undetected ($g>22.0$) 1.5\,min before the ADDem detection,
then brightened by more than 3.7\,mag in less than 1.3\,min, reaching a peak of $g=18.25$ (4.9\,mag above quiescence).
The flux declined to half its peak within 2.6\,min,
followed by a plateau at $g\simeq20.7$, before falling below the detection limit after 14 min.
ADDem detected the flare in all five cameras near its peak ($V=17.4$) and followed its subsequent decay.

The rapid rise and gradual decay are characteristic of an M-dwarf flare.
Such flares are powered by magnetic reconnection and accompanied by a hot ($\sim10^4$ K) continuum that dominates the blue optical emission \citep{Kowalski2013}.
Durations of 10--20\,min and amplitudes of several magnitudes are common in M-dwarf flares  \citep{Davenport2016, Webb2021, Aizawa2022}.
Although the $\Delta g\simeq4.9$ mag amplitude is large, flares exceeding five magnitudes have been reported in wide-field surveys \citep{Schmidt2019}.

\subsubsection{Solar System Objects}

Five of the two-station detections are cataloged main-belt asteroids:
(1816) Liberia ($V = 16.1$),
(180614) 2004 FV116 ($V = 18.1$),
(107378) 2001 CU36 ($V = 17.5$),
(68696) 2002 CX173 ($V = 18.0$)
and (127579) 2003 AJ58 ($V = 18.5$),
at geocentric distances of 0.9--1.9\,AU and apparent angular velocities of $25''$--$37''\,\mathrm{hr}^{-1}$.
Their coincidence is expected, as objects beyond $\sim0.65$\,AU exhibit less than $1''$ of parallax across our 472-km baseline, well within our $3''$ matching radius.
JPL Horizons\footnote{NASA/JPL's online Solar System ephemeris service.} places each of the five asteroids within $0\farcs3$ of its ZTF alert position at the exposure midpoint.
Their forced-photometry light curves show the expected ``parabolic'' rise and decline in flux as the objects move across the fixed photometric position.
The motion is confirmed by visual inspection of successive exposures.

\begin{figure}[ht!]
    \centering
    \includegraphics[width=\linewidth]{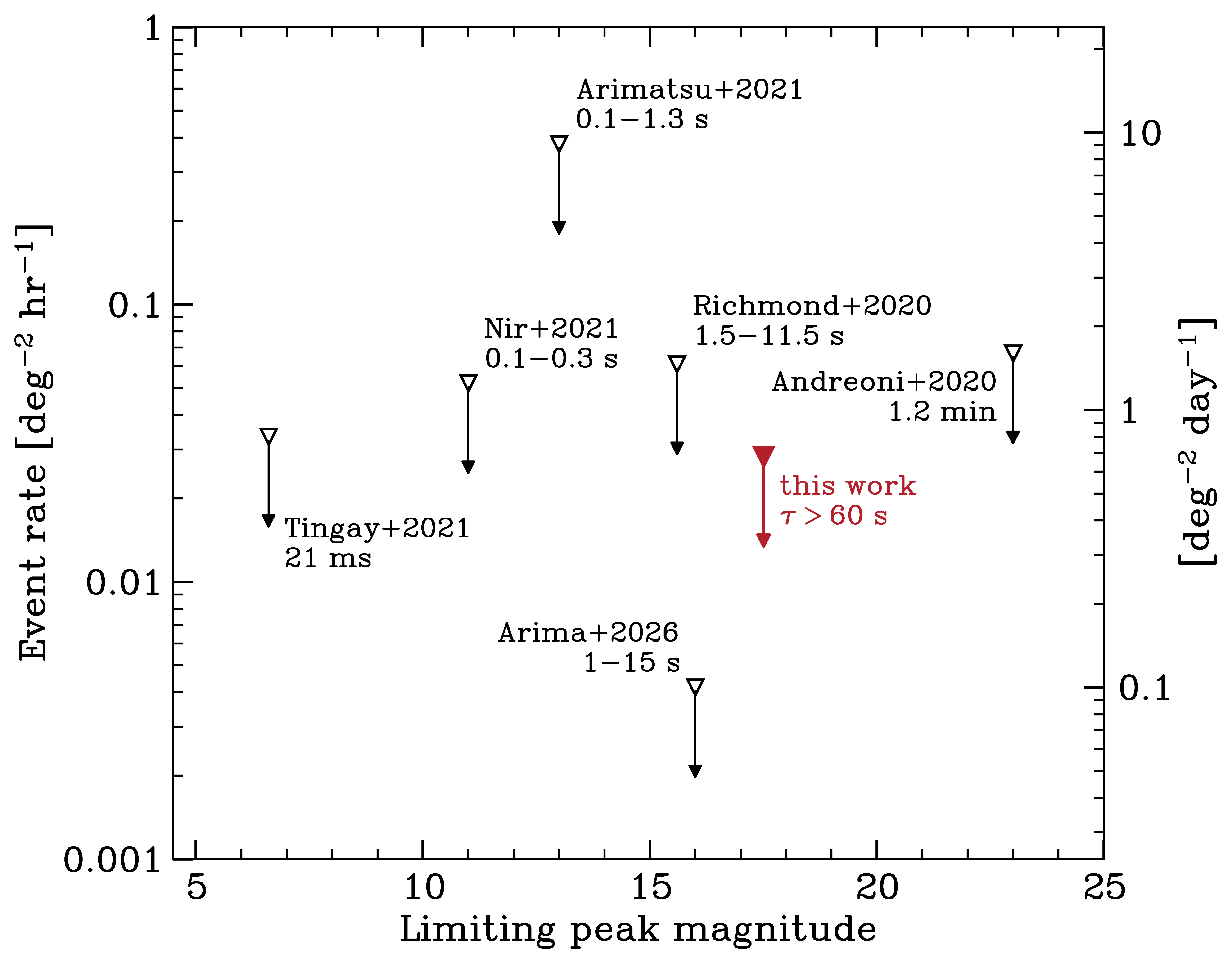}
    \caption{
    Event rate versus limiting magnitude for short-timescale optical transient searches.
    Open triangles indicate published 95\% confidence upper limits from different surveys, with their corresponding timescales:
    \cite{Tingay2021}, using two small wide-field cameras with 21-ms exposures;
    W-FAST (0.1--0.3\,s; \citealt{Nir2021});
    OASES (0.1--1.3\,s; \citealt{Arimatsu2021});
    the Tomo-e Gozen prototype (1.5--11.5\,s; \citealt{Richmond2020});
    Tomo-e Gozen (1--15\,s; \citealt{Arima2026});
    and the Deeper, Wider, Faster survey using DECam (1.2\,min; \citealt{Andreoni2020}).
    The red triangle shows the 95\% upper limit from this work for events lasting at least 60\,s.
    }
    \label{fig:rates}
\end{figure}

\subsection{Upper Limits}

For comparison, \citet{Arima2026} monitored the Earth's shadow at 1\,fps with Tomo-e Gozen on the Kiso 41-inch telescope.
Their effective area--time exposure of $790$\,deg$^2$\,hr, yielded a 95\% upper limit of $0.10$\,deg$^{-2}$\,day$^{-1}$ for 1--15\,s events down to $m\,\simeq\,17$
(excluding their single 2-s detection). 
Our upper limit of $0.67$\,deg$^{-2}$\,day$^{-1}$ is approximately seven times less constraining, reflecting our $7.4\times$ smaller area–time exposure.
Furthermore, the two surveys probe different timescales: our longer integrations dilute short-duration events, limiting our sensitivity to $V\simeq15.5$ for 10-s bursts, compared with $V\simeq17.5$ for events lasting at least 60\,s.

Figure \ref{fig:rates} compares our results with other previously published upper limits.
Our rate upper limit is among the lowest reported,
although direct comparisons are complicated by differences in limiting magnitude and event duration.
This is the first such constraint from simultaneous observations with modern wide-field survey instruments at geographically separated sites.

\begin{figure*}[ht!]
    \centering
    \includegraphics[width=\linewidth]{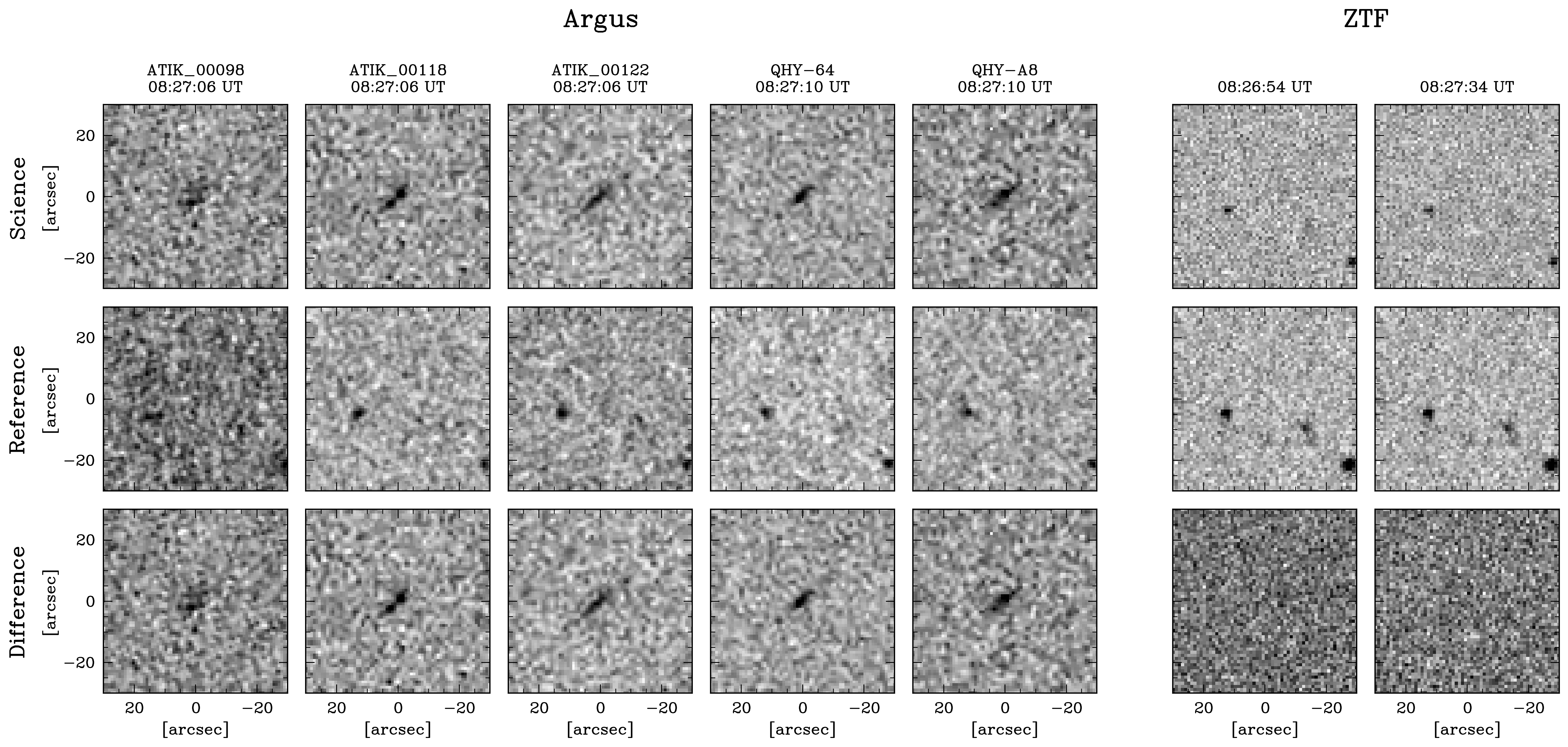}
    \caption{
    Example of a 17th-mag glint detected by all five Argus ADDem cameras but absent from the two contemporaneous ZTF exposures.
    Columns show the five ADDem cameras (left) and two ZTF exposures (right), with observation times indicated in UT.
    Rows show the science, reference, and difference images.
    The coincident detections across all five ADDem cameras demonstrate that multi-camera coincidence at a single site does not eliminate satellite glints.
    }
    \label{fig:lnsd_glint}
\end{figure*}

\subsection{Glints in LNSD Telescope Arrays}

We also consider whether LNSD telescope arrays can suppress satellite glints by requiring coincident detections across multiple cameras.
This is particularly relevant as time-domain astronomy moves toward large, cost-effective LNSD facilities, such as the Argus Array \citep{Law2022}.
Given the distances of orbital debris and satellites,
their glints are expected to produce coincident detections in closely spaced telescopes,
whereas geographically separated telescopes would observe them at different sky positions due to parallax.

Indeed, Figure~\ref{fig:lnsd_glint} shows a 17th-mag glint detected by all five ADDem cameras but absent from the two contemporaneous ZTF exposures at the same sky position.
For a fully projected baseline of 472 km, an object in LEO (500--2,000\,km) would exhibit a parallax of approximately $13^\circ$--$42^\circ$,
placing it well outside the ZTF field of view ($\sim7.3^\circ$ across).
At typical MEO and GEO distances ($\sim10^4$--$4\times10^4$ km), the expected parallax is instead of order $0.75^\circ$--$2.7^\circ$,
allowing glints to remain within the ZTF field of view but at different sky positions.
We identified a $g\simeq17.5$ glint in one of the contemporaneous ZTF exposures (and absent from the following one), located $1.33^\circ$ from the ADDem detection and only $0\farcm4$ from the expected parallax locus, implying a range of $\sim2\times10^4$\,km.
This source had an elongation of 1.52 and a FWHM of 3.2 pixels.
Two other glints were detected within $5'$ of the parallax locus, at implied ranges of $6$--$7\times10^3$\,km, but with smaller elongations (1.1--1.3).
We therefore cannot confidently associate any of these detections with the ADDem glint.

A detailed analysis of satellite-glint rates is beyond the scope of this work.
The interested reader is referred to \cite{Tanaka2025} and \cite{MegiasHomar2026b} for recent studies.

Overall, Figure \ref{fig:lnsd_glint} shows that multi-camera coincidence at a single site cannot, by itself, establish an astrophysical origin for non-repeating SMOB candidates. 
We expect this limitation to persist at fainter magnitudes, where glints may arise from smaller reflectors with different geometries.
Deeper observations would test this expectation.

Precise relative astrometry of coincident detections in overlapping fields could, however, enable LNSD telescope arrays to constrain the distances of nearby orbital glints through parallax.
For two cameras separated by a projected baseline $B_\perp$, a glint at distance $L$ exhibits an angular displacement $\Delta\theta \simeq B_\perp/L$. 
At GEO distances ($\sim36,000$\,km), this corresponds to approximately $5.7$ mas per meter of baseline. 
For a representative 10-m baseline, the expected parallax is $\sim2\farcs1$, $0\farcs21$, and $0\farcs057$ at distances of $10^3$, $10^4$, and $3.6\times10^4$\,km, respectively. 
Thus, milliarcsecond astrometry could allow LNSD arrays like Argus to identify orbital glints through parallax.

\section{Conclusions}\label{conclusion}

We conducted a two-station search for sub-minute optical bursts (SMOBs) using ZTF and ADDem,
obtaining $106.7\,{\rm deg^2\,hr}$ of simultaneous area–time coverage.
We detected no SMOBs, setting a 95\% confidence upper limit of $0.028$\,deg$^{-2}$\,hr$^{-1}$ ($0.68$\,deg$^{-2}$\,day$^{-1}$) for events brighter than $V\sim 17.5\,{\rm mag}$ lasting at least 60\,s, assuming unit detection efficiency.
The coincident detections surviving our two-station selection were identified as one stellar flare and five known Solar System objects.

We also demonstrated that Large-N, Small-D (LNSD) telescope arrays remain susceptible to coincident satellite glints,
even when coincident detections are required in multiple cameras.
Geographically separated observations can reject this foreground through parallax,
complementing searches within the Earth's deep umbra.
As wide-field, high-cadence surveys move toward all-sky coverage,
multi-station observing offers a practical route to validating fast optical transients.

While recent searches have emphasized second- and sub-second cadences,
SMOBs may also last tens of seconds,
for which greater photometric depth is particularly important.
Future two-station campaigns should therefore prioritize deeper observations and larger simultaneous area–time coverage.
We have begun a second two-station campaign to expand the simultaneous area–time coverage of this search.

%% Please use the acknowledgment and contribution environments. This will 
%% be anonomyized when the "anonymous" style option is used. 
\begin{acknowledgments}
The data and catalogs underlying the results presented in this paper are available from the corresponding author upon reasonable request.

We thank S. M. Kahn, J. A. Tyson, A. Drake and E. Bellm for insightful discussions.
WM, HC, and NL are supported by Schmidt Sciences and Alex Gerko.
The Argus Array is a component of the Eric and Wendy Schmidt Observatory System co-funded by Alex Gerko.

Claude (\texttt{Fable 5.1}) was used to assist with the development of plotting scripts, the automation of selected analysis tasks and minor language edits.
The authors take full responsibility for the scientific results.
\end{acknowledgments}

%% To help institutions obtain information on the effectiveness of their 
%% telescopes the AAS Journals has created a group of keywords for telescope 
%% facilities.
%
%% Following the acknowledgments section, use the following syntax and the
%% \facility{} or \facilities{} macros to list the keywords of facilities used 
%% in the research for the paper.  Each keyword is check against the master 
%% list during copy editing.  Individual instruments can be provided in 
%% parentheses, after the keyword, but they are not verified.
\facilities{PO:1.2m, ADDem}

\software{Astropy \citep{astropy:2022},
          Astroquery \citep{ginsburg2019astroquery},
          SciPy \citep{virtanen2020scipy},
          Matplotlib \citep{matplotlib:2007},
          NumPy \citep{harris2020numpy},
          pandas \citep{mckinney2010pandas},
          Smplotlib \citep{jiaxuan_li}}

%% For this sample we use BibTeX plus aasjournalv7.bst to generate the
%% the bibliography. The sample7.bib file was populated from ADS. To
%% get the citations to show in the compiled file do the following:
%%
%% pdflatex sample7.tex
%% bibtext sample7
%% pdflatex sample7.tex
%% pdflatex sample7.tex

\bibliography{sample701}{}
\bibliographystyle{aasjournalv7}

%% This command is needed to show the entire author+affiliation list when
%% the collaboration and author truncation commands are used.  It has to
%% go at the end of the manuscript.
%\allauthors

%% Include this line if you are using the \added, \replaced, \deleted
%% commands to see a summary list of all changes at the end of the article.
%\listofchanges

\end{document}